\documentclass[aps, pra, twocolumn, superscriptaddress]{revtex4-2}

\usepackage{braket}    
\usepackage{amsmath, amssymb, amsthm} 
\usepackage{amsthm}
\usepackage{graphicx}
\usepackage{capt-of}
\usepackage{microtype}
\newtheorem{theorem}{Theorem}
\newtheorem{corollary}{corollary}

\newtheorem{definition}{definition}

\newtheorem{lemma}{lemma}

\begin{document}
	
	\title{Probabilistic Conversion and Distillation of Block Coherent States under Strictly Block-Incoherent Operations}
	
		\author{Chunqing Zhong, Tinggui Zhang$^{\dag}$ \\
		\small \textit{School of Mathematics and Statistics,} \\
		\small \textit{Hainan Normal University, Haikou, 571158, China} \\
		\small \textit{$^{\dag}$ Correspondence to tinggui333@163.com}}

		\bigskip
	\bigskip

	\begin{abstract}
		Block coherence extends standard quantum coherence to a block structure composed of orthogonal subspaces, and is an important resource in quantum information processing. We study the probability transformation of pure block coherent states under strict block incoherent operations, as well as the problem of single-pass distillation of the target pure state from a mixed state. We find that the pure state transformation can be achieved with a non-zero probability if and only if the block coherence rank of the source state is not less than that of the target state. Subsequently, we introduce the block probability vector and tail monotonicity, derived the optimal success probability for the transformation, and establish the necessary and sufficient conditions for separating the pure block coherent components through block non-coherent projections to achieve mixed state distillation. For mixed states with orthogonal pure state decompositions, we further provide a closed-form expression for the maximum distillation probability, which is the weighted sum of the optimal probabilities of each component. These results provide a quantitative single-pass framework for the probabilistic manipulation of block coherence and can serve as a reference for the design of coherence processing protocols with uncertain success rates. 
	\end{abstract}
	
	\maketitle
	
	\section{Introduction}
	Quantum coherence, originating from the superposition principle of quantum mechanics, is one of the core concepts in quantum information science \cite{ref1,ref2}. In the resource theory of coherence, diagonal states under a fixed reference basis are regarded as free states, meanwhile, the allowed free operations determine which coherence transformations are physically meaningful \cite{ref3,ref4}. This framework has led to a series of coherence measures with clear operational significance \cite{ref5,ref10}, and has promoted the widespread application of coherence in tasks such as distributed quantum protocols \cite{ref6}, experimental quantum information processing \cite{ref7}, quantum algorithms \cite{ref8}, and quantum thermodynamics \cite{ref10}. Therefore, investigating how coherence is converted, distilled, and consumed under different free operations is not only a fundamental issue in quantum resource theory, but also relevant to the design and optimization of practical quantum protocols.
	
	Standard coherence theory relies on a pre-selected orthogonal basis. A natural and physically meaningful generalization is block coherence: decomposing the Hilbert space into several mutually orthogonal subspaces
	\[
	\mathcal{H} = \bigoplus_{\alpha=1}^{m} \mathcal{H}_{\alpha},
	\]
	and treating superpositions between different subspaces as a resource \cite{ref11}. In this framework, block-diagonal states are free states, while coherence within each block is not regarded as a resource. In recent years, generalized coherence based on positive operator-valued measures \cite{ref12,ref13}, block coherence measures \cite{ref14,ref15}, geometric properties and quantum state discrimination \cite{ref16}, coherence between subspaces \cite{ref17}, and the interconversion between block coherence and multipartite entanglement \cite{ref18} have all been extensively studied. Meanwhile the resource-theoretic structure of block coherence has also been progressively clarified. Dey et al. introduced block-incoherent operations, strictly block-incoherent operations (SBIO), and physically block-incoherent operations, and systematically analyzed quantum state transformations under these free operations \cite{ref19}. In particular, recent work has shown that, under SBIO, deterministic transformations of pure states can be fully characterized by the majorization relation between the block probability vectors of the input and output states \cite{ref20}. Meanwhile, the construction, comparison, and ordering relations of block coherence measures have also been further developed \cite{ref21}. These works have laid a solid foundation for the deterministic manipulation of block coherence.
	
	For standard coherence, deterministic and probabilistic transformations have a long research history. Early works investigated the optimal deterministic transformation of coherent states \cite{ref22}, and subsequently, to analyze the probabilistic manipulation of coherence, researchers have successively introduced more general stochastic incoherent operations \cite{ref24}, genuinely incoherent operations \cite{ref25}, and stochastic strictly incoherent operations \cite{ref26}. The probabilistic distillation of coherence was explicitly proposed in Ref. \cite{ref27} while the framework of probabilistic transformations for general quantum resources \cite{ref28} and bound coherence under strictly incoherent operations \cite{ref29} further revealed the role of failure branches and the limitations of deterministic transformations.
	
	The single-shot scenario is particularly critical when only a single copy of a quantum state is available. Optimal probability distillation \cite{ref30}, approximate distillation \cite{ref31}, coherence filtering under strictly incoherent operations \cite{ref32}, and probabilistic coherence conversion \cite{ref33} have provided an increasingly complete theoretical characterization of single-shot manipulation of standard coherence. Meanwhile, related works have investigated the impact of different quantum operation hierarchies on the manipulation capabilities of coherence and entanglement \cite{ref34}, and experimentally demonstrated single-shot coherence distillation \cite{ref35} . Furthermore, synergistic assisted distillation in many-body systems \cite{ref37}, catalytic coherence manipulation \cite{ref38,ref39}, and virtual distillation protocols \cite{ref40} have further expanded the operational scope of coherence resource manipulation. These advances demonstrate the significant application value of probabilistic coherence manipulation. However, the probabilistic conversion of block coherence is fundamentally different from that of standard coherence. The free operations of SBIO act on the entire subspace rather than individual basis vectors; meanwhile, intra-block coherence is regarded as a free resource, so criteria relying solely on standard coherence vectors cannot fully reflect the constraints imposed by block decomposition. Although deterministic pure state conversion has been characterized in Ref. \cite{ref20}, and block coherence measures have been systematically studied in Ref. \cite{ref21}, the theory of single-shot probabilistic conversion allowing failure branches remains incomplete. Specifically, the following three questions lack a unified answer: First, what are the minimal structural conditions under which a pure block-coherent state can be converted to a target state with non-zero probability; second, when these conditions are satisfied, how is the maximum success probability precisely determined by the block structure of the quantum state; third, how can the conclusions for pure states be generalized to the probabilistic distillation of mixed states.
	
	This paper studies the above problems under the framework of finite-dimensional fixed-block decomposition. Firstly, we prove that in SBIO, a pure state can complete the transformation with a non-zero probability if and only if the block coherence rank of the source state is not less than that of the target state. This conclusion provides a qualitative feasibility criterion for the probabilistic transformation. Secondly, we introduce the block probability vector and the tail monotonicity quantity, and derive the exact expression of the maximum success probability. Again, we extend the analysis to mixed states and establish the necessary and sufficient conditions for achieving the probability distillation of the target pure state through block non-coherent projection. For mixed states with orthogonal pure state decomposition, we further obtain the closed-form expression of the maximum distillation probability and present a geometric illustration showing the feasible regions and probability distributions corresponding to different target states. The above results provide a unified single-theory framework for the probabilistic transformation and distillation of block coherence, and lay the foundation for subsequent research on approximate transformation, multi-copy distillation, and noisy block coherence protocols.
	
	The remaining parts of this paper are arranged as follows: Section II introduces the necessary symbols, block coherence, and the basic definitions of SBIO; Section III studies the probabilistic transformation of pure block coherent states under SBIO; Section IV establishes the theory of probability distillation for mixed states and presents geometric examples; Section V summarizes the entire paper and discusses possible research directions.

\section{Preliminaries}

Let $\mathcal{H}$ be a finite-dimensional Hilbert space with a fixed orthogonal decomposition 
\begin{equation*}
	\mathcal{H} = \bigoplus_{\alpha=1}^m \mathcal{H}_\alpha.
\end{equation*}
The corresponding mutually orthogonal projectors are denoted by $\{\Pi_\alpha\}_{\alpha=1}^m$, satisfying $\sum_{\alpha=1}^m \Pi_\alpha = I$.

Here, $m$ is the number of blocks and $d_\alpha = \dim \mathcal{H}_\alpha$ is the dimension of each block. When all $d_\alpha = 1$, the block coherence reduces to the standard coherence. The block dephasing map \cite{ref11,ref19} \(\Delta\) is defined as
\begin{equation}
	\Delta(\rho) = \sum_{\alpha=1}^m \Pi_\alpha \rho \Pi_\alpha.
\end{equation}
A state is a block incoherent state \cite{ref11,ref12,ref13,ref19} if it is invariant under this map (i.e., \(\rho = \Delta(\rho)\)). Such a state is a block-diagonal state, thus, intra-block coherence is considered a free resource.

\paragraph{Block probability vectors}
For pure states \(|\psi\rangle, |\phi\rangle \in \mathcal{H}\), their block decompositions \cite{ref20} are given by
\begin{align*}
	|\psi\rangle &= \sum_{\alpha=1}^m |\psi_\alpha\rangle, \quad &|\psi_\alpha\rangle &= \Pi_\alpha|\psi\rangle, \\
	|\phi\rangle &= \sum_{\beta=1}^m |\phi_\beta\rangle, \quad &|\phi_\beta\rangle &= \Pi_\beta|\phi\rangle.
\end{align*}
The corresponding block probability vectors \cite{ref20} are
\begin{equation*}
	\mathbf{x} = (x_1, x_2, \dots, x_m), \qquad \mathbf{y} = (y_1, y_2, \dots, y_m),
\end{equation*}
with
\begin{equation*}
	x_\alpha = \||\psi_\alpha\rangle\|^2 = \operatorname{Tr}(\Pi_\alpha|\psi\rangle\langle\psi|),
\end{equation*}
\begin{equation*}
	y_\beta = \||\phi_\beta\rangle\|^2 = \operatorname{Tr}(\Pi_\beta|\phi\rangle\langle\phi|).
\end{equation*}
The normalized block vectors are defined as
\begin{equation*}
	|\hat{\psi}_\alpha\rangle = \frac{|\psi_\alpha\rangle}{\sqrt{x_\alpha}}, \qquad |\hat{\phi}_\beta\rangle = \frac{|\phi_\beta\rangle}{\sqrt{y_\beta}}.
\end{equation*}
For \(|\psi\rangle, |\phi\rangle \in \mathcal{H}\), define their respective supports as
\begin{equation*}
	\operatorname{supp}(\mathbf{x}) = \{\alpha : \Pi_\alpha|\psi\rangle \neq 0\} = \{\alpha : x_\alpha > 0\},
\end{equation*}
\begin{equation*}
	\operatorname{supp}(\mathbf{y}) = \{\beta : \Pi_\beta|\phi\rangle \neq 0\} = \{\beta : y_\beta > 0\}.
\end{equation*}
The block coherence rank denotes the number of non-zero elements in the support set, and is defined as
\begin{equation}
	r_b(\psi) = |\operatorname{supp}(\mathbf{x})|.
\end{equation}

\paragraph{Block-incoherent projection operator.}
A projection operator \(P\) is called block-incoherent if it can be written as
\begin{equation*}
	P = \sum_{\alpha=1}^m P_\alpha,
	\qquad
	P_\alpha^2 = P_\alpha = P_\alpha^\dagger,
	\qquad
	P_\alpha \in \mathcal{L}(\mathcal{H}_\alpha).
\end{equation*}
Equivalently, \(P\) satisfies
\begin{equation*}
	P = \Delta(P),
\end{equation*}
i.e., \(P\) is block-diagonal, and within each block it can project onto an arbitrary subspace, where \(P_\alpha\) denotes the orthogonal projection operator acting on the \(\alpha\)-th block space \(\mathcal{H}_\alpha\).

\paragraph{Pure block coherent subspace.}
Let \(\rho\) be a quantum state. If there exists a block-incoherent projection operator \(P\) such that
\begin{equation}
	\frac{P\rho P}{\operatorname{Tr}(P\rho P)} = |\psi\rangle\langle\psi|
\end{equation}
is a pure state, then the image space \(\mathcal{S} = P\mathcal{H}\) is called a  pure block coherent subspace of \(\rho\). Equivalently, there exist \(p>0\) and a pure block coherent state \(|\psi\rangle\) such that
\begin{equation*}
	P\rho P = p|\psi\rangle\langle\psi|.
\end{equation*}

\paragraph{Majorization relation}
Let two vectors be $\mathbf{a} = (a_1, a_2, \dots, a_m)$ and $\mathbf{b} = (b_1, b_2, \dots, b_m)$. We say that $a$ is majorized\cite{ref42,ref43} by $b$ (denoted as $\mathbf{a} \prec \mathbf{b}$) if and only if
\begin{equation}
	\sum_{i=1}^j a_i^\downarrow \le \sum_{i=1}^j b_i^\downarrow, \quad \forall j = 1, 2, \dots, m-1,
\end{equation}
and $\sum_{i=1}^m a_i^\downarrow = \sum_{i=1}^m b_i^\downarrow $.

Here, $(a_1^\downarrow, a_2^\downarrow, \dots, a_m^\downarrow)$ and $(b_1^\downarrow, b_2^\downarrow, \dots, b_m^\downarrow)$ are the sorted vectors of $\mathbf{a}$ and $\mathbf{b}$ in descending order, respectively, satisfying $a_1^\downarrow \ge a_2^\downarrow \ge \dots \ge a_m^\downarrow$ and $b_1^\downarrow \ge b_2^\downarrow \ge \dots \ge b_m^\downarrow$.

Define the tail monotone as
\begin{equation}
	C_k(a) = \sum_{i=k}^m a_i^\downarrow,
\end{equation}
where $a_i^\downarrow$ is the $i$-th element of $a$ sorted in descending order. From the equivalent relation of majorization, we have $\mathbf{a} \prec \mathbf{b}$ if and only if $C_k(\mathbf{a}) \ge C_k(\mathbf{b}), \quad \forall k \in \{1, \dots, m\}$.

\paragraph{ Probabilistic instruments and probabilistic transformations}
In the resource theory of block coherence, a probabilistic transformation is described by a quantum instrument, i.e., a collection of completely positive (CP) maps \(\{\Phi, \Psi\}\) such that the total map \(\mathcal{E} = \Phi + \Psi\) is completely positive and trace-preserving (CPTP). Here, \(\Phi\) is the successful branch, and \(\Psi\) is the failure branch.

In terms of Kraus operators, we write
\begin{equation*}
	\Phi(\rho) = \sum_j M_j \rho M_j^\dagger, \qquad
	\Psi(\rho) = \sum_l N_l \rho N_l^\dagger,
\end{equation*}
and the Kraus operators satisfy the completeness relation
\begin{equation*}
	\sum_j M_j^\dagger M_j + \sum_l N_l^\dagger N_l = I.
\end{equation*}
The total channel
\begin{equation}
	\mathcal{E}(\rho) = \sum_j M_j \rho M_j^\dagger + \sum_l N_l \rho N_l^\dagger
\end{equation}
must be a free operation. This requirement ensures that the probabilistic transformation does not generate block coherence beyond what is allowed by the resource theory.

Given an initial pure state \(|\psi\rangle\), the probability of obtaining the successful outcome is
\begin{equation*}
	P = \operatorname{Tr}\left( \sum_j M_j |\psi\rangle\langle\psi| M_j^\dagger \right) = \sum_j \| M_j |\psi\rangle \|^2.
\end{equation*}
If the successful branch is required to output a target pure state \(|\phi\rangle\), we demand
\begin{equation}
	\sum_j M_j |\psi\rangle \langle \psi| M_j^\dagger
	=
	P \, |\phi\rangle \langle \phi|.
\end{equation}

\begin{definition}[Strictly Block Incoherent Operation, \cite{ref19}]
	A SBIO is a completely positive trace-preserving (CPTP) map $\Lambda(\rho) = \sum_j K_j \rho K_j^\dagger$ such that for all $j$ and for any state $\rho$,
	\begin{equation}
		\Delta(K_j \rho K_j^\dagger) = K_j \Delta(\rho) K_j^\dagger.
	\end{equation}
	Equivalently, every Kraus operator $K_j$ takes the form
	\begin{equation}
		K_j = \sum_{\alpha=1}^m \Pi_{\pi_j(\alpha)} C_{j,\alpha} \Pi_\alpha,
	\end{equation}
	where $\pi_j$ is a permutation of the block indices, and $C_{j,\alpha}: \mathcal{H}_\alpha \to \mathcal{H}_{\pi_j(\alpha)}$ is a linear map. That is, each Kraus branch maps each input block $\alpha$ to a single output block $\pi_j(\alpha)$.
\end{definition}

\begin{lemma}
	For pure states \(|\psi\rangle\) and \(|\phi\rangle \in \mathcal{H}\), a transformation under SBIO is possible if and only if the block probability vector $\mathbf{x} $ of \(|\psi\rangle\) is majorized by the block probability vector $\mathbf{y} $ of \(|\phi\rangle\), i.e.
	 $\mathbf{x} \prec \mathbf{y} $. \cite{ref20}
\end{lemma}

\section{Probabilistic Block Coherence Conversion under SBIO}
\label{sec:ideal_conversion}

This section primarily investigates the probabilistic transformation of pure states under SBIO. In probabilistic transformations, we allow the existence of failure branches. The successful branch is responsible for outputting the target state, while the failure branches absorb the remaining weights. This makes the threshold for probabilistic conversion significantly lower than that for deterministic conversion. Subsequently, we will investigate the conditions under which an initial state \(|\psi\rangle\) can be transformed into a target pure state \(|\phi\rangle\) with a positive probability \(P\) under SBIO operations.

\begin{theorem}
	Let the block probability vectors of pure states \(|\psi\rangle\) and \(|\phi\rangle\) be 
	\begin{equation*}
		\mathbf{x} = (x_1, x_2, \dots, x_m), \qquad \mathbf{y} = (y_1, y_2, \dots, y_m),
	\end{equation*}
	respectively. Define the supports as
	\begin{equation*}
		\operatorname{supp}(\mathbf{x}) = \{\alpha : x_\alpha > 0\}, \qquad \operatorname{supp}(\mathbf{y}) = \{\beta : y_\beta > 0\}.
	\end{equation*}
	Then, there exists an SBIO probabilistic instrument that achieves the transformation \(|\psi\rangle \to |\phi\rangle\) with some positive probability \(P > 0\), if and only if
	\begin{equation*}
		r_b(\psi) \ge r_b(\phi).
	\end{equation*}
\end{theorem}
\begin{proof}
	Suppose there exists a SBIO operation that achieves the transformation \(|\psi\rangle \to |\phi\rangle\) with probability \(P > 0\). Then there must exist at least one nonzero successful Kraus branch \(M\). By the rank-one condition of the output pure state, every non-zero branch must output the same pure state and \(M|\psi\rangle\) must be proportional to \(|\phi\rangle\). Without loss of generality, let 
	\begin{equation*}
		M|\psi\rangle = \sqrt{p}|\phi\rangle,
	\end{equation*}
	where \(p > 0\) is the success probability of this branch.
	
	Any SBIO Kraus operator has the form
	\begin{equation*}
		M = \sum_{\alpha} \Pi_{\pi(\alpha)} C_\alpha \Pi_\alpha,
	\end{equation*}
	where \(\pi\) is a permutation of the block labels, and \(C_\alpha: \mathcal{H}_\alpha \to \mathcal{H}_{\pi(\alpha)}\) is a linear map.
	
	For any target block \(\beta \in \operatorname{supp}(\mathbf{y})\), we have \(y_\beta > 0\), hence \(\Pi_\beta |\phi\rangle \neq 0\). From \(M|\psi\rangle = \sqrt{p}|\phi\rangle\), we obtain
	\begin{equation}
		\Pi_\beta M |\psi\rangle = \sqrt{p} \Pi_\beta |\phi\rangle \neq 0.
	\end{equation}
	On the other hand, using \(\Pi_\beta \Pi_{\pi(\alpha)} = \delta_{\beta, \pi(\alpha)} \Pi_\beta\), we have
	\begin{equation}
		\begin{aligned}
		\Pi_\beta M |\psi\rangle &= \Pi_\beta \left( \sum_{\alpha} \Pi_{\pi(\alpha)} C_\alpha \Pi_\alpha \right) |\psi\rangle \\
		&= \Pi_\beta C_{\pi^{-1}(\beta)} |\psi_{\pi^{-1}(\beta)}\rangle.
		\end{aligned}
	\end{equation}
	Since the above expression is nonzero, we must have \(|\psi_{\pi^{-1}(\beta)}\rangle \neq 0\), i.e.,
	\begin{equation*}
		x_{\pi^{-1}(\beta)} > 0.
	\end{equation*}
	Therefore, \(\pi^{-1}(\beta) \in \operatorname{supp}(\mathbf{x})\).
	
	Because \(\pi^{-1}\) is injective, different \(\beta \in \operatorname{supp}(\mathbf{y})\) correspond to different \(\pi^{-1}(\beta) \in \operatorname{supp}(\mathbf{x})\). Consequently,
	\begin{equation}
	r_b(\psi) \ge r_b(\phi).
	\end{equation}
	This completes the proof of necessity.
	
     Conversely, we assume \(r_b(\psi) \ge r_b(\phi)\). Then there exists an injective map
		\begin{equation*}
			\sigma: \operatorname{supp}(\mathbf{y}) \to \operatorname{supp}(\mathbf{x}).
		\end{equation*}
		Since for all \(\beta \in \operatorname{supp}(\mathbf{y})\), we have \(x_{\sigma(\beta)} > 0\) and \(y_\beta > 0\), define
		\begin{equation}
			P_0 = \min_{\beta \in \operatorname{supp}(\mathbf{y})} \frac{x_{\sigma(\beta)}}{y_\beta} > 0.
		\end{equation}
		Take any \(0 < P \le P_0\), and construct the successful Kraus operator
		\begin{equation}
			M = \sum_{\beta \in \operatorname{supp}(\mathbf{y})} \sqrt{\frac{P y_\beta}{x_{\sigma(\beta)}}} |\hat{\phi}_\beta\rangle \langle \hat{\psi}_{\sigma(\beta)}|,
		\end{equation}
		where the normalized block vectors are defined as
		\begin{equation}
			|\hat{\phi}_\beta\rangle = \frac{\Pi_\beta |\phi\rangle}{\sqrt{y_\beta}}, \qquad |\hat{\psi}_{\sigma(\beta)}\rangle = \frac{\Pi_{\sigma(\beta)} |\psi\rangle}{\sqrt{x_{\sigma(\beta)}}}.
		\end{equation}
		Direct calculation yields
		\begin{align}
			M|\psi\rangle &= \sum_{\beta \in \operatorname{supp}(\mathbf{y})} \sqrt{\frac{P y_\beta}{x_{\sigma(\beta)}}} |\hat{\phi}_\beta\rangle \langle \hat{\psi}_{\sigma(\beta)} | \psi \rangle \nonumber \\
			&= \sqrt{P} \sum_{\beta \in \operatorname{supp}(\mathbf{y})} \sqrt{y_\beta} |\hat{\phi}_\beta\rangle \nonumber \\
			&= \sqrt{P} |\phi\rangle.
		\end{align}
		Therefore, the success probability is \(\|M|\psi\rangle\|^2 = P > 0\).
		
		Since 
		\begin{equation}
			M^\dagger M = \sum_{\beta \in \operatorname{supp}(\mathbf{y})} \frac{P y_\beta}{x_{\sigma(\beta)}} |\hat{\psi}_{\sigma(\beta)}\rangle \langle \hat{\psi}_{\sigma(\beta)}|,
		\end{equation}
		and \(\frac{P y_\beta}{x_{\sigma(\beta)}} \le \frac{P_0 y_\beta}{x_{\sigma(\beta)}} \le 1\), and the different \(|\hat{\psi}_{\sigma(\beta)}\rangle\) are mutually orthogonal, we have
		\begin{equation*}
			M^\dagger M \le I.
		\end{equation*}
		Thus, by supplementing the failure branch 
		\begin{equation*}
			N = \sqrt{I - M^\dagger M},
		\end{equation*}
		we obtain a CPTP SBIO instrument. Since \(M\) only maps the input block \(\sigma(\beta)\) to the output block \(\beta\), and \(\sigma\) is injective, \(M\) is a legitimate SBIO Kraus branch. Therefore, there exists an SBIO probabilistic instrument that achieves \(|\psi\rangle \to |\phi\rangle\) with positive probability \(P\).
	\end{proof}

		\begin{corollary}
		Two pure block coherent states \(|\psi\rangle\) and \(|\phi\rangle\) can be mutually interconverted with some non-zero probability if and only if
		\begin{equation*}
			r_b(\psi) = r_b(\phi),
		\end{equation*}
		where \(r_b\) denotes the block coherence rank.
	\end{corollary}
	\begin{proof}
		 According to Theorem 1, the transformation \(|\psi\rangle \to |\phi\rangle\) can be achieved with a non-zero probability if and only if \(r_b(\psi) \ge r_b(\phi)\). Conversely, for the reverse transformation \(|\phi\rangle \to |\psi\rangle\) to be possible, we must have \(r_b(\phi) \ge r_b(\psi)\). For mutual interconvertibility, both conditions must hold simultaneously, which implies \(r_b(\psi) = r_b(\phi)\).
	\end{proof}

Theorem 1 shows that for any given input state \(|\psi\rangle\) and target state \(|\phi\rangle\), there exists a SBIO probabilistic instrument that can complete this conversion with a positive probability \(P > 0\) only if the block coherence rank of the input state is not less than that of the target state (i.e., \(r_b(\psi) \ge r_b(\phi)\), meaning the number of non-zero blocks in the input state must be no less than that of the output state). This conclusion from the perspective of resource theory explains that the SBIO operation cannot create new non-zero blocks out of thin air and constitutes a strict necessary condition for all successful transformations. However, Theorem 1 only provides a qualitative feasibility criterion, answering the question "Is the conversion possible?" but does not quantify the efficiency of the conversion. To further explore the limits that this conversion process can reach under the condition of allowing the conversion, we must delve from the macroscopic constraint of block coherence rank to the specific numerical structure of the block probability vector. Therefore, we introduce tail monotones based on probability accumulation and present the exact expression for the maximum success probability \(P_{\max}\) in the following Theorem.

	\begin{theorem}
		Let the block probability vectors of pure states \(|\psi\rangle\) and \(|\phi\rangle\) be \(\mathbf{x}=(x_1,\dots,x_m)\) and \(\mathbf{y}=(y_1,\dots,y_m)\), respectively. Define the tail monotone as
		\begin{equation*}
			C_k(\mathbf{x})=\sum_{i=k}^m x_i^\downarrow,\qquad
			C_k(\mathbf{y})=\sum_{i=k}^m y_i^\downarrow.
		\end{equation*}
		Then, under SBIO, allowing failure branches, the maximum success probability of the probabilistic transformation \(|\psi\rangle\to|\phi\rangle\) is
		\begin{equation*}
			P_{\max}^{\rm SBIO}(\mathbf{x}\to\mathbf{y})
			=
			\min_{k:\,C_k(\mathbf{y})>0}
			\frac{C_k(\mathbf{x})}{C_k(\mathbf{y})}.
		\end{equation*}
	
	\end{theorem}
	
	\begin{proof}
	Let the successful Kraus operators be \(\{K_j\}\). By the definition of SBIO,
	\begin{equation*}
		K_j = \sum_{\alpha=1}^m \Pi_{\pi_j(\alpha)} C_{j,\alpha} \Pi_\alpha,
	\end{equation*}
	where each \(\pi_j\) is a block permutation. Let
	\begin{equation*}
		p_j = \|K_j|\psi\rangle\|^2, \qquad P = \sum_j p_j.
	\end{equation*}
	Since the total successful output is \(\Phi(|\psi\rangle\langle\psi|) = P|\phi\rangle\langle\phi|\), i.e., \(\sum_j K_j|\psi\rangle\langle\psi|K_j^\dagger = P|\phi\rangle\langle\phi|\), the rank-one condition implies that every non-zero branch satisfies
	\begin{equation*}
		K_j|\psi\rangle = e^{i\theta_j}\sqrt{p_j}|\phi\rangle.
	\end{equation*}
	Projecting onto the \(\pi_j(\alpha)\)-th output block yields
	\begin{equation}
		C_{j,\alpha}|\psi_\alpha\rangle = e^{i\theta_j}\sqrt{p_j}|\phi_{\pi_j(\alpha)}\rangle.
	\end{equation}
	Taking the squared norm on both sides gives
	\begin{equation*}
		p_j y_{\pi_j(\alpha)} = \|C_{j,\alpha}|\psi_\alpha\rangle\|^2.
	\end{equation*}
	From \(K_j^\dagger K_j = \sum_\alpha \Pi_\alpha C_{j,\alpha}^\dagger C_{j,\alpha} \Pi_\alpha\) and \(\sum_j K_j^\dagger K_j \le I\), we have \begin{equation*}
		\sum_j C_{j,\alpha}^\dagger C_{j,\alpha} \le I_\alpha.
	\end{equation*}
	
	Define the vector \(z_\alpha := \sum_j p_j y_{\pi_j(\alpha)}\). 	Therefore,
\begin{align}
	z_\alpha &= \sum_j p_j y_{\pi_j(\alpha)} = \sum_j \| C_{j,\alpha} |\psi_\alpha\rangle \|^2 \nonumber \\
	&= \langle\psi_\alpha| \sum_j C_{j,\alpha}^\dagger C_{j,\alpha} |\psi_\alpha\rangle \nonumber \\
	&\le \langle\psi_\alpha|\psi_\alpha\rangle \nonumber \\
	&= x_\alpha
	\label{eq:41}
\end{align}
	Hence, \(z_\alpha \le x_\alpha.\)
	
	Meanwhile, we can write \(\mathbf{z} = P \sum_j \frac{p_j}{P} \pi_j(\mathbf{y})\). The tail monotone \(C_k\) is invariant under block permutations and is a non-negative, homogeneous, concave function:
	\begin{equation}
		\begin{split}
			C_k(\mathbf{z}) &= P \cdot C_k\left( \sum_j \frac{p_j}{P} \pi_j(\mathbf{y}) \right) \\
			&\ge \sum_j p_j C_k(\pi_j(\mathbf{y})) \\
			&= P C_k(\mathbf{y}).
		\end{split}
		\label{eq:42}
	\end{equation}
	From \eqref{eq:41} and the monotonicity of the tail monotone with respect to component-wise order, we have
	\begin{equation}
		C_k(\mathbf{z}) \le C_k(\mathbf{x}).
		\label{eq:43} 
	\end{equation}
	Combining \eqref{eq:42} and \eqref{eq:43}, we obtain
	\begin{equation}
		P C_k(\mathbf{y}) \le C_k(\mathbf{x}).
	\end{equation}
	Therefore, for all \(k\) with \(C_k(\mathbf{y}) > 0\),
	\begin{equation}
		P_{\max} \le \min_{k:\,C_k(\mathbf{y})>0} \frac{C_k(\mathbf{x})}{C_k(\mathbf{y})}.
	\end{equation}
	Let
	\begin{equation}
		P_\star=\min_{k:\,C_k(\mathbf{y})>0}\frac{C_k(\mathbf{x})}{C_k(\mathbf{y})}.
	\end{equation}
	
	If \(P_\star=1\), then \(C_k(\mathbf{x})\ge C_k(\mathbf{y}),\ \forall k\), i.e., \(\mathbf{x}\prec\mathbf{y}\). From lemma~1, it follows that there exists an SBIO  channel that deterministically realizes \(|\psi\rangle\to|\phi\rangle\); hence the success probability is \(P=P_\star=1\).
	
	If \(P_\star = 0\), since \(0 \le P \le P_\star\), we have \(P = P_\star = 0\).
	
	If  \(0<P_\star<1\), define the intermediate block probability vector
	\begin{equation}
		\mathbf{r}=P_\star\mathbf{y}+(1-P_\star)\mathbf{e}_1,\qquad \mathbf{e}_1=(1,0,\dots,0).
	\end{equation}
	Without loss of generality, rearrange the block indices such that \(y_1 \geq y_2 \geq \dots \geq y_m\). For \(k\ge 2\), \(C_k(\mathbf{r})=P_\star C_k(\mathbf{y})\le C_k(\mathbf{x})\); for \(k=1\), \(C_1(\mathbf{r})=C_1(\mathbf{x})=1\). Thus \(\mathbf{x}\prec\mathbf{r}\). From lemma~1, it follows that there exists an SBIO channel that deterministically transforms \(|\psi\rangle\) into a pure state \(|r\rangle\) with block probability vector \(\mathbf{r}\), that is, there exists a deterministic SBIO map \(\mathcal{E}(\rho) = \sum_l L_l \rho L_l^\dagger\) with \(\sum_l L_l^\dagger L_l = I\), satisfying
	\begin{equation*}
		\mathcal{E}(|\psi\rangle\langle\psi|) = |r\rangle\langle r|.
	\end{equation*}

Next, we define the filtering Kraus operator \(M\) that maps the intermediate state \(|r\rangle\) to the target state \(|\phi\rangle\):
	\begin{equation*}
		M=\sum_{\beta:\,r_\beta>0}\sqrt{\frac{P_\star y_\beta}{r_\beta}}|\hat{\phi}_{\beta}\rangle\langle\hat{r}_\beta|,
	\end{equation*}
	Direct calculation gives
	\begin{align*}
		M|r\rangle
		&=
		\sum_\beta \sqrt{\frac{P_\star y_{\beta}}{r_\beta}}|\hat{\phi}_{\beta}\rangle
		\langle\hat{r}_\beta|
		\left(\sum_{\beta'}\sqrt{r_{\beta'}}|\hat{r}_{\beta'}\rangle\right)
		\nonumber\\
		&=
		\sqrt{P_\star}\sum_\beta \sqrt{y_{\beta}}|\hat{\phi}_{\beta}\rangle
		=
		\sqrt{P_\star}|\phi\rangle.
	\end{align*}
	Also, since \(r_\beta\ge P_\star y_{\beta}\),
	\begin{equation*}
		M^\dagger M=\sum_\beta \frac{P_\star y_{\beta}}{r_\beta}|\hat{r}_\beta\rangle\langle\hat{r}_\beta|\le I.
	\end{equation*}
	Define the corresponding failure operator by
	\begin{equation*}
		N=\sqrt{I-M^\dagger M},
	\end{equation*}
Therefore, the successful branch of the composite instrument is implemented by the following set of Kraus operators:
\begin{equation*}
	\{ML_l\},
\end{equation*}
and the failure branch is implemented by the set of Kraus operators:
\begin{equation*}
	\{NL_l\}.
\end{equation*}
Since \(M\), \(N\), and each \(L_l\) are strictly block incoherent, all \(ML_l\) and \(NL_l\) are also valid SBIO Kraus operators. 

The completeness relation is given by:
\begin{align*}
	&\sum_l (ML_l)^\dagger (ML_l) + \sum_l (NL_l)^\dagger (NL_l) \nonumber \\
	&= \sum_l L_l^\dagger (M^\dagger M + N^\dagger N) L_l \nonumber \\
	&= \sum_l L_l^\dagger (M^\dagger M + N^2) L_l \nonumber \\
	&= \sum_l L_l^\dagger L_l = I.
\end{align*}

Therefore, the successful output of the composite instrument is
\begin{align*}
	\sum_l ML_l |\psi\rangle\langle\psi| L_l^\dagger M^\dagger 
	&= M \left( \sum_l L_l |\psi\rangle\langle\psi| L_l^\dagger \right) M^\dagger \nonumber \\
	&= M |r\rangle\langle r| M^\dagger \nonumber \\
	&= P_\star |\phi\rangle\langle\phi|.
\end{align*}

    Thus, the success probability is \(P_\star\), then \(P_{\max}\ge P_\star\). Combining with the upper bound gives \(P_{\max}=P_\star\).

\end{proof}

	Theorem 2 reveals that the maximum success rate of the pure state probability transformation is entirely determined by the "tail monotones" of the probability vectors of the input state and the target state blocks. This result not only transforms the abstract quantum operations into specific algebraic computations, but also profoundly reveals that the transformation probability is limited by the most "demanding" local component in the probability distribution. To more intuitively demonstrate the specific application and calculation process of Theorem 2, we consider a specific example in a four-dimensional Hilbert space \(\mathcal{H}\).

{\bf Example 1}: 
We give an example of probabilistic conversion of pure states. Consider a four-dimensional Hilbert space \(\mathcal{H}\), let the input pure state be
\begin{equation*}
	|\psi\rangle = \sqrt{0.50}|0\rangle + \sqrt{0.40}|1\rangle + \sqrt{0.05}|2\rangle + \sqrt{0.05}|3\rangle.
\end{equation*}
Then the corresponding probability vector is \[\mathbf{p} = (0.50, 0.40, 0.05, 0.05).\]

The target state is
\begin{equation*}
	|\phi\rangle = \sqrt{0.60}|0\rangle + \sqrt{0.20}|1\rangle + \sqrt{0.10}|2\rangle + \sqrt{0.10}|3\rangle.
\end{equation*}
The corresponding probability vector is \[\mathbf{q} = (0.60, 0.20, 0.10, 0.10).\]

Here, we consider a block structure of \(1+1+2\), with corresponding projection operators \(\Pi_1, \Pi_2\), and \(\Pi_3\):
\begin{align*}
	\Pi_1 &= |0\rangle\langle0|, \\
	\Pi_2 &= |1\rangle\langle1|, \\
	\Pi_3 &= |2\rangle\langle2| + |3\rangle\langle3|.
\end{align*}
This yields the orthogonal decomposition \(\mathcal{H} = \mathcal{H}_1 \oplus \mathcal{H}_2 \oplus \mathcal{H}_3\), where \(\dim\mathcal{H}_1 = 1\), \(\dim\mathcal{H}_2 = 1\), and \(\dim\mathcal{H}_3 = 2\).

Then, the block probability vectors of the input state and the target state are
\begin{equation*}
	\mathbf{x} = (0.50, 0.40, 0.10), \qquad \mathbf{y} = (0.60, 0.20, 0.20).
\end{equation*}
It is easy to see that \(\mathbf{x} \nprec \mathbf{y}\), so deterministic conversion is impossible. 
However, the supports are identical, i.e., \(|\operatorname{supp}(\mathbf{x})| = |\operatorname{supp}(\mathbf{y})| = 3\), allowing for conversion with positive probability.

Calculating the tail monotones (after sorting the vectors in descending order) yields

\begin{align*}
	C_1(\mathbf{x}) &= C_1(\mathbf{y}) = 1; \\
	C_2(\mathbf{x}) &= 0.40 + 0.10 = 0.50,\\ 
	C_2(\mathbf{y}) &= 0.20 + 0.20 = 0.40; \\
	C_3(\mathbf{x}) &= 0.10, \qquad C_3(\mathbf{y}) = 0.20.
\end{align*}

Therefore,
\begin{equation*}
	P_{\max} = \min\left\{1, \frac{0.50}{0.40}, \frac{0.10}{0.20}\right\} = \min\left\{1, 1.25, 0.50\right\} = 0.50.
\end{equation*}

To present the overall situation of the conversion probability more intuitively, we map the block probability vector onto the probability simplex of three-dimensional vectors. As shown in Figure 1, through the geometric terrain map, the probability conversion areas under different input and output states can be clearly observed.

\begin{figure*}[htbp]
	\centering
	\includegraphics[width=\textwidth]{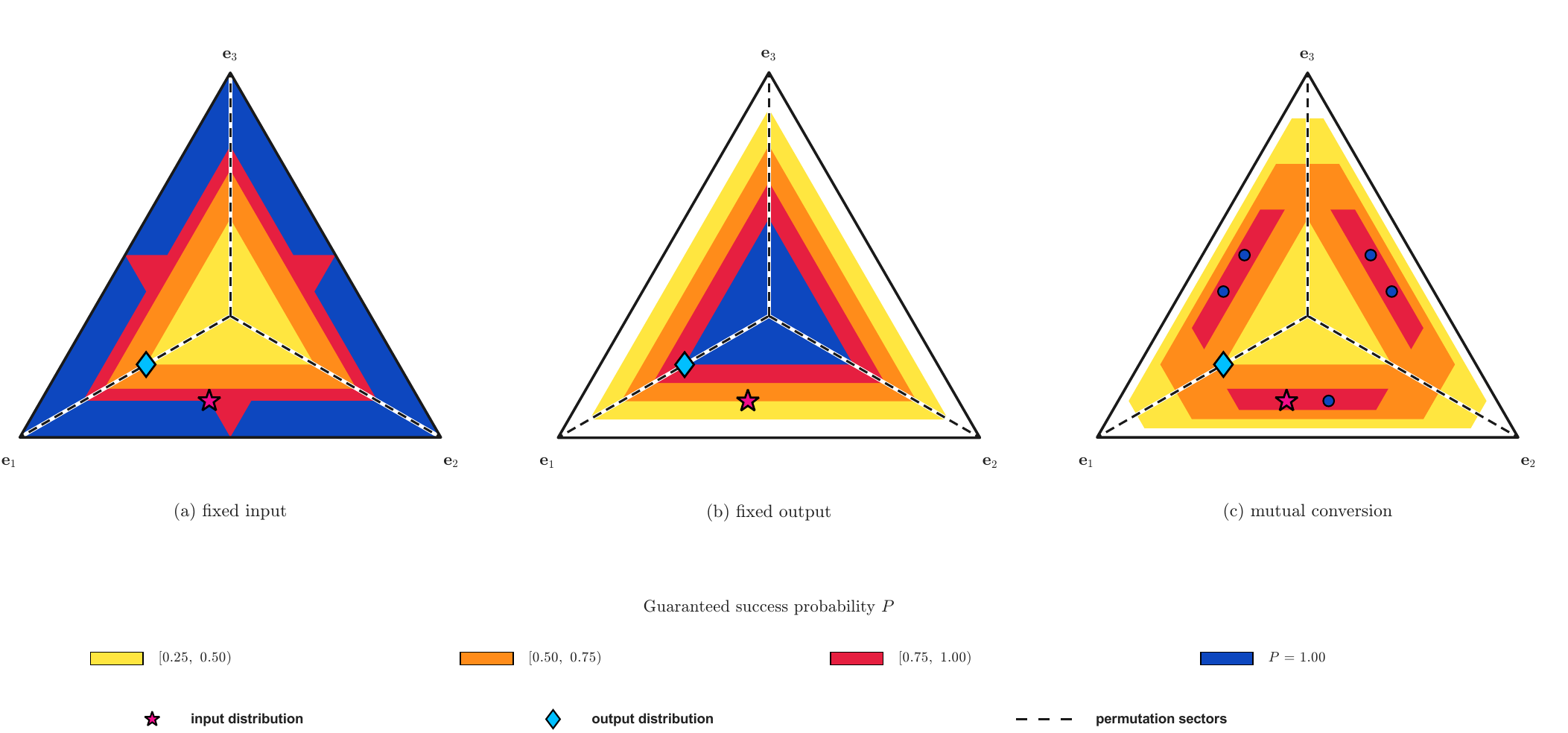}
	\caption{The geometric structure of probabilistic pure-state conversion. Subfigure (a) fixes the input state \(\mathbf{x}\) and illustrates the success probability distribution for all reachable target states \(\mathbf{y}\); subfigure (b) fixes the target state \(\mathbf{y}\) and shows the input region that can be successfully converted into this state; and subfigure (c) displays the mutual conversion region. The color intensity in the figure represents the magnitude of the guaranteed success probability P.  The dark blue region in the figure represents a success probability of \(P=1\).}
	\label{Fig.1}
\end{figure*}

In Fig.~1, we take the block probability vector of the input state as \(\mathbf{x} = (0.50, 0.40, 0.10)\), and the block probability vector of the target pure state as \(\mathbf{y} = (0.60, 0.20, 0.20)\). The triangle represents the simplex composed of three block probabilities, i.e., \((y_1, y_2, y_3)\) with \(y_1 + y_2 + y_3 = 1\), and the vertices respectively correspond to \(e_1 = (1, 0, 0)\), \(e_2 = (0, 1, 0)\), and \(e_3 = (0, 0, 1)\).In subfigure (a), the input block probability vector $\mathbf{x}$ is fixed, and each point in the shaded area represents a possible target block probability vector $\mathbf{y}$ (corresponding to a target state).
In subfigure (b), the output block probability vector $\mathbf{y}$ is fixed, and each point in the shaded area represents a possible input block probability vector $\mathbf{x}$ (corresponding to an input state). In subfigure (c), with the input block probability vector $\mathbf{x}$ fixed, each point in the shaded area represents a target block probability vector $\mathbf{y}$ that satisfies the condition for mutual conversion. The mapping between the color regions and conversion probabilities is as follows: the white region represents conversion probability \(P < 0.25\); the yellow region represents \(P \in [0.25, 0.50)\); the orange region represents \(P \in [0.50, 0.75)\); the red region represents \(P \in [0.75, 1.00)\); and the blue region represents \(P = 1\), which satisfies the deterministic conversion condition \(\mathbf{x} \prec \mathbf{y}\). Furthermore, in subfigure (c), the five blue dots and one red star represent the target pure-state points that can be deterministically converted with fixed input pure-state.

\section{Probabilistic Block Coherence Distillation for Mixed States}

In this section, we first establish the necessary and sufficient conditions for distilling the target pure block-coherent state \(|\phi\rangle\) from an arbitrary mixed state \(\rho\) with nonzero probability. These conditions depend primarily on the pure block-coherent subspace extracted by block-incoherent projections. We then further derive the maximum success probability achievable in mixed-state distillation under the following structural assumption.

\begin{theorem}
	Let \(\rho\) be an initial mixed state. Then there exists a SBIO operation that distills a target pure state \(|\phi\rangle\) with non-zero probability if and only if there exists a block-incoherent projection operator P 
	such that
	\begin{equation*}
		\frac{P\rho P}{\operatorname{Tr}(P\rho P)} = |\psi\rangle\langle\psi|
	\end{equation*}
	is a pure state, and its block coherence rank satisfies
	\begin{equation*}
		r_b(\psi) \ge r_b(\phi).
	\end{equation*}
\end{theorem}

\begin{proof}
 Assume there exists a block-incoherent projection operator \(Q\) such that
\begin{equation*}
	Q\rho Q=p|\psi\rangle\langle\psi|,
	\qquad
	p=\operatorname{Tr}(Q\rho Q)>0,
\end{equation*}
and \(r_b(\psi)\ge r_b(\phi)\). Let \(x_\alpha=\|\Pi_\alpha|\psi\rangle\|^2\). Because \(r_b(\psi)\ge r_b(\phi)\), there exists an injective map
\begin{equation*}
	\sigma:\operatorname{supp}(\mathbf{y})\to\operatorname{supp}(\mathbf{x}).
\end{equation*}
Define
\begin{equation*}
	K_0=
	\sum_{\beta\in\operatorname{supp}(\mathbf{y})}
	\Pi_\beta C_{\sigma(\beta)}\Pi_{\sigma(\beta)},
\end{equation*}
where
\begin{equation}
	C_{\sigma(\beta)}|\psi_{\sigma(\beta)}\rangle
	=
	\lambda|\phi_\beta\rangle.
\end{equation}
Then define the successful Kraus operator as
\begin{equation*}
	K=K_0 Q.
\end{equation*}
We have 
\begin{align*}
    K\Delta(\rho)K^\dagger &= (K_0Q)\Delta(\rho)(Q^\dagger K_0^\dagger)\\
	&= K_0 \Delta(Q\rho Q^\dagger) K_0^\dagger \\
	&= \Delta(K_0 Q \rho Q^\dagger K_0^\dagger) \\
	&= \Delta(K \rho K^\dagger),
\end{align*}
therefore, \(K\) is a valid SBIO operator.

Since \(Q|\psi\rangle=|\psi\rangle\), we have
\begin{equation}
	K|\psi\rangle
	=
	K_0 Q|\psi\rangle
	=
	K_0|\psi\rangle
	=
	\lambda|\phi\rangle.
\end{equation}
Thus,
\begin{equation}
	\begin{split}
		K\rho K^\dagger 
		&= K_0 Q\rho Q K_0^\dagger = K_0 (Q\rho Q) K_0^\dagger \\
		&= p K_0 |\psi\rangle\langle\psi| K_0^\dagger = p\lambda^2 |\phi\rangle\langle\phi|.
	\end{split}
\end{equation}

Let \(C_{\sigma(\beta)} = \lambda \tilde{C}_{\sigma(\beta)}\), where \(\tilde{C}_{\sigma(\beta)}\) is an arbitrary fixed linear map satisfying \(\tilde{C}_{\sigma(\beta)}|\psi_{\sigma(\beta)}\rangle = |\phi_\beta\rangle\). Then,
\begin{equation*}
	K_0^\dagger K_0 = \lambda^2 \sum_{\beta \in \operatorname{supp}(\mathbf{y})} \Pi_{\sigma(\beta)} \tilde{C}_{\sigma(\beta)}^\dagger \tilde{C}_{\sigma(\beta)} \Pi_{\sigma(\beta)}.
\end{equation*}
Let \(M\) be the maximum eigenvalue of \(\tilde{C}_{\sigma(\beta)}^\dagger \tilde{C}_{\sigma(\beta)}\) among all \(\beta\). Then,
\begin{equation*}
	K_0^\dagger K_0 \le \lambda^2 M I.
\end{equation*}
Hance, 
\begin{align*}
	K^\dagger K &= Q K_0^\dagger K_0 Q = Q \lambda^2 M I Q \\
	&\le \lambda^2 M Q \le \lambda^2 M I
\end{align*}
which means it suffices to choose \(\lambda \le \frac{1}{\sqrt{M}}\) to ensure \(K^\dagger K \le I\). Therefore, the success probability is
\begin{equation*}
	\operatorname{Tr}(K\rho K^\dagger)
	=
	p\lambda^2>0,
\end{equation*}
and the conditioned output is
\begin{equation*}
	\frac{K\rho K^\dagger}{\operatorname{Tr}(K\rho K^\dagger)}
	=
	|\phi\rangle\langle\phi|.
\end{equation*}
Hence \(|\phi\rangle\) can be distilled with non-zero probability.

	Conversely, we assume there exists a SBIO operation that distills \(\rho\) to \(|\phi\rangle\) with non-zero probability. The operation is given by a set of SBIO Kraus operators \(\{K_n\}\) satisfying \(\sum_n K_n^\dagger K_n \le I\), and
	\begin{equation*}
		\frac{\sum_n K_n \rho K_n^\dagger}{\operatorname{Tr}[\sum_n K_n \rho K_n^\dagger]} = |\phi\rangle\langle\phi|.
	\end{equation*}
	Since each non-zero branch must output the same pure state,
	\begin{equation*}
		K_n \rho K_n^\dagger = p_n |\phi\rangle\langle\phi|, \qquad p_n \ge 0.
	\end{equation*}
	Pick a non-zero branch \(K\) satisfying \(K \rho K^\dagger = p_0 |\phi\rangle\langle\phi|\), where \(p_0 > 0\). Any SBIO Kraus operator can be written as \(K = \sum_{\alpha} \Pi_{\pi(\alpha)} C_\alpha \Pi_\alpha\). 
	
	Define $P_\alpha$ as the support projection of $C_\alpha^\dagger C_\alpha$, i.e., the orthogonal projection onto $(\ker C_\alpha)^\perp$ in $\mathcal{H}_\alpha$. 
	It satisfies $P_\alpha^2 = P_\alpha = P_\alpha^\dagger$ and $C_\alpha P_\alpha = C_\alpha$. Let \(P = \sum P_\alpha\), hence \(K = KP\), and
	\begin{equation}
		K P \rho P K^\dagger = K \rho K^\dagger.
	\end{equation}
	we have
	\begin{equation*}
		K \rho K^\dagger = K(P\rho P)K^\dagger = p_0 |\phi\rangle\langle\phi|.
	\end{equation*}
	Since \(\pi\) is a permutation, different input blocks map to different output blocks. Moreover, \(C_\alpha\) is injective on the support of \(P_\alpha\), so \(K\) is injective on the entire support \(P\mathcal{H} = \bigoplus_\alpha P_\alpha \mathcal{H}_\alpha\). Hence for any \(X \ge 0\) and $\mathrm{supp}(X)\subseteq P\mathcal{H}$, we have
	\begin{equation}
		\operatorname{rank}(K X K^\dagger) = \operatorname{rank}(X).
	\end{equation}
	Taking \(X = P\rho P\) yields
	\begin{equation}
		\operatorname{rank}(P\rho P) = \operatorname{rank}(K P\rho P K^\dagger) = \operatorname{rank}(p_0 |\phi\rangle\langle\phi|) = 1.
	\end{equation}
	Therefore \(P\rho P = p|\psi\rangle\langle\psi|\) for some pure state \(|\psi\rangle\) and \(p > 0\), and hence
	\begin{equation}
		\frac{P\rho P}{\operatorname{Tr}(P\rho P)} = |\psi\rangle\langle\psi|
	\end{equation}
	is pure state.
	
	Finally, from \(K\rho K^\dagger \propto |\phi\rangle\langle\phi|\) and \(P\rho P \propto |\psi\rangle\langle\psi|\), we obtain
	\begin{align*}
		K\rho K^\dagger 
		&= K(P\rho P)K^\dagger \\
		&= K(p|\psi\rangle\langle\psi|)K^\dagger \\
		&= p(K|\psi\rangle)(\langle\psi|K^\dagger).
	\end{align*}
	Therefore,
	\begin{equation}
		p(K|\psi\rangle)(\langle\psi|K^\dagger) = p_0|\phi\rangle\langle\phi|.
	\end{equation}
	Since the right-hand side is a rank-one pure-state outer product, we have \(K|\psi\rangle \propto |\phi\rangle\).
	
	Since \(K\) is an SBIO operator, it maps each input block \(\alpha\) to a single output block \(\pi(\alpha)\). If \(|\phi_\beta\rangle \neq 0\) for some output block \(\beta\), then there must exist a unique \(\alpha = \pi^{-1}(\beta)\) such that \(|\psi_\alpha\rangle \neq 0\). Because \(\pi^{-1}\) is injective, different \(\beta\) correspond to different \(\alpha\). Therefore, the number of non-zero blocks of the output state \(|\phi\rangle\) cannot exceed that of the input state \(|\psi\rangle\), i.e., \(r_b(\phi) \le r_b(\psi)\). This proves necessity.
\end{proof}

Theorem 3 not only provides the necessary and sufficient condition for successful purification of a mixed state, but also reveals its underlying physical mechanism: that a mixed state \(\rho\) can be purified because, under the screening of a certain block incoherent projection \(P\), it must expose an effective pure state core \[\frac{P\rho P}{\mathrm{Tr}(P\rho P)}\] that satisfies the rank condition. However, Theorem 3 only confirms the existence of this "resource" from a global macroscopic perspective, but does not touch upon how to maximize the extraction efficiency through specific operational structures. In actual quantum information processing, the mixed states we encounter often have more complex internal structures. If a set of mutually exclusive orthogonal projections \(P_i\) can be found, and \(\rho\) can be perfectly decomposed into a series of mutually orthogonal pure state ensembles, then we can transform the complex problem of mixed states into a simple problem of pure state conversion. Under this orthogonal decomposition framework, the overall operational limit becomes clear and calculable. Based on this structured perspective, Theorem 4 will provide the exact analytical expression for the maximum purification probability of the mixed state, that is, the overall maximum success rate is equal to the weighted average of the maximum success rates of each orthogonal pure state branch.

\begin{theorem}
	Suppose there exist finitely many pure block coherent states \(|\psi_i\rangle\) and weights \(p_i > 0\) such that
	\[
	\rho = \sum_{i=1}^r p_i |\psi_i\rangle\langle\psi_i|, \quad \sum_{i=1}^r p_i = 1.
	\]
	Define block-incoherent projections \[P_i = \sum_{\alpha: x_{i\alpha} > 0} |\hat{\psi}_{i\alpha}\rangle\langle\hat{\psi}_{i\alpha}|,\]
	where \(P_i P_j = 0\) for \(i \neq j\), and \(P_i \rho P_i = p_i |\psi_i\rangle\langle\psi_i|\).Then,
	\[
	P_{\max}(\rho \to \phi) = \sum_{i=1}^r p_i \min_{k: C_k(\mathbf{y})>0} \frac{C_k(\mathbf{x}_i)}{C_k(\mathbf{y})},
	\]
	where \(\mathbf{x}_i\) is the block probability vector of \(|\psi_i\rangle\).
\end{theorem}

\begin{proof}
	Let \(f_\mathbf{y}(\mathbf{x}) = \min_{k:C_k(\mathbf{y})>0} \frac{C_k(\mathbf{x})}{C_k(\mathbf{y})}\). For each block-incoherent projection \(P_i\) such that 
	\[
	\frac{P_i \rho P_i}{\text{Tr}(P_i \rho P_i)} = |\psi_i\rangle\langle\psi_i|.
	\]
	Applying Theorem 2 to this pure state \(|\psi_i\rangle\), there exists an SBIO probabilistic instrument with successful Kraus operators \(\{K_{i, j}\}_j\) satisfying
	\begin{equation}
		\sum_j K_{i, j} |\psi_i\rangle\langle\psi_i| K_{i, j}^\dagger = f_\mathbf{y}(\mathbf{x}_i)|\phi\rangle\langle\phi|.
	\end{equation}
	Define \(\widetilde{K}_{i, j} = K_{i, j} P_i\). Since \(P_i\) is a block-incoherent projection and \(K_{i, j}\) is an SBIO Kraus operator, the composite operator \(K_{i, j} P_i\) is still a valid SBIO Kraus operator. Thus,
	\begin{equation}
		\begin{aligned}
			&\sum_{i, j} \widetilde{K}_{i, j} \rho \widetilde{K}_{i, j}^\dagger \\
			&= \sum_i \sum_j K_{i,j} P_i \rho P_i K_{i, j}^\dagger \\
			&= \sum_i p_i \sum_j K_{i, j} |\psi_i\rangle\langle\psi_i| K_{i, j}^\dagger \\
			&= \sum_i p_i f_\mathbf{y}(\mathbf{x}_i) |\phi\rangle\langle\phi|.
		\end{aligned}
	\end{equation}
	Next, we check the completeness relation. Since \(\{K_{i, j}\}_j\) represents only the successful branches, \(\sum_j K_{i, j}^\dagger K_{i, j} \le I\). Therefore,
	\begin{equation}
		\sum_{i, j} \widetilde{K}_{i, j}^\dagger \widetilde{K}_{i, j} 
		= \sum_i P_i \left( \sum_j K_{i, j}^\dagger K_{i, j} \right) P_i
		\le \sum_i P_i \le I.
	\end{equation}
	Thus, we can supplement the failure branch
	\begin{equation}
		N = \sqrt{I - \sum_{i, j} P_i K_{i, j}^\dagger K_{i, j} P_i},
	\end{equation}
	which is block-diagonal and hence a legitimate SBIO Kraus operator. Consequently, we obtain a CPTP SBIO probabilistic instrument with success probability \(\sum_ip_i f_\mathbf{y}(\mathbf{x}_i)\). Therefore, 
	\begin{equation}
	P_{\max}(\rho \to \phi) \ge \sum_i p_i f_\mathbf{y}(\mathbf{x}_i).
	\label{eq:130}
    \end{equation}

	Conversely, Let a pure-state decomposition of \(\rho\) be
	\[
	\rho = \sum_{i=1}^r p_i|\psi_i\rangle\langle\psi_i|,
	\qquad p_i>0,
	\qquad
	\sum_i p_i=1,
	\]
	where \(|\psi_i\rangle\) are normalized. Assume the successful Kraus operators of an SBIO probabilistic instrument are \(\{K_n\}\), satisfying
	\[
	\sum_n K_n\rho K_n^\dagger = P_{\mathrm{suc}}|\phi\rangle\langle\phi|.
	\]
	If \(P_{\mathrm{suc}}=0\), the conclusion holds trivially; hence, we assume \(P_{\mathrm{suc}}>0\) in the following.
	
	Define \(A_n=K_n\rho K_n^\dagger\). Then \(A_n\ge0\), and
	\[
	\sum_n A_n = P_{\mathrm{suc}}|\phi\rangle\langle\phi|.
	\]
	The right-hand side is a rank-one positive operator, while each \(A_n\) is positive semi-definite. Therefore, the image space of every \(A_n\) must be contained in \(\operatorname{span}\{|\phi\rangle\}\). Thus, for each \(n\), there exists \(q_n\ge0\) such that
	\[
	K_n\rho K_n^\dagger = q_n|\phi\rangle\langle\phi|,
	\qquad
	\sum_n q_n=P_{\mathrm{suc}}.
	\]
	By substituting \(\rho = \sum_i p_i |\psi_i\rangle\langle\psi_i|\), we obtain:
	\[
	\sum_i p_i K_n |\psi_i\rangle\langle\psi_i| K_n^\dagger = q_n |\phi\rangle\langle\phi|.
	\]
	Since the right-hand side is a rank-one operator and each term on the left is positive semi-definite, every non-zero term in the sum must be proportional to \(|\phi\rangle\langle\phi|\). 
	Consequently, there exist complex numbers \(c_{ni}\) such that
	\[
	K_n|\psi_i\rangle = c_{ni}|\phi\rangle.
	\]
	Now, fixing an index \(i\), define
	\[
	\alpha_i = \sum_n |c_{ni}|^2.
	\]
	Applying the same SBIO instrument to the pure state \(|\psi_i\rangle\), the successful output is
	\[
	\sum_n K_n|\psi_i\rangle\langle\psi_i|K_n^\dagger = \left(\sum_n|c_{ni}|^2\right) |\phi\rangle\langle\phi| = \alpha_i|\phi\rangle\langle\phi|.
	\]
	Since \(\{K_n\}\) originates from a valid probabilistic instrument, we have
	\[
	\sum_n K_n^\dagger K_n\le I.
	\]
	Therefore, we can supplement the failure branch
	\[
	N=\sqrt{I-\sum_nK_n^\dagger K_n}.
	\]
	Because each \(K_n\) is an SBIO Kraus operator, \(\sum_nK_n^\dagger K_n\) is block-diagonal. Thus, \(N\) is also block-diagonal and serves as a valid SBIO failure branch. Consequently, \(\{K_n\}\) can be regarded as an SBIO probabilistic instrument that transforms \(|\psi_i\rangle\) to \(|\phi\rangle\) with a success probability of \(\alpha_i\).
	
	By Theorem 2,
	\[
	\alpha_i \le P_{\max}^{\mathrm{SBIO}}(\mathbf{x}_i\to \mathbf{\mathbf{y}}) = \min_{k:\,C_k(\mathbf{y})>0} \frac{C_k(\mathbf{x}_i)}{C_k(\mathbf{y})} = f_\mathbf{y}(\mathbf{x}_i).
	\]
	Finally, utilizing the linearity of the trace,
	\[
	\begin{aligned}
		P_{\mathrm{suc}}
		&= \operatorname{Tr}\left[\sum_n K_n\rho K_n^\dagger\right] \\
		&= \sum_i p_i \operatorname{Tr}\left[\sum_n K_n|\psi_i\rangle\langle\psi_i|K_n^\dagger\right] \\
		&= \sum_i p_i \left(\sum_n\|K_n|\psi_i\rangle\|^2\right) \\
		&= \sum_i p_i\alpha_i.
	\end{aligned}
	\]
	Substituting the term-by-term upper bound above, we obtain
	\[
	P_{\mathrm{suc}} \le \sum_{i=1}^r p_i f_\mathbf{y}(\mathbf{x}_i) = \sum_{i=1}^r p_i \min_{k:\,C_k(\mathbf{y})>0} \frac{C_k(\mathbf{x}_i)}{C_k(\mathbf{y})}.
	\]
	Therefore,
	\[
	P_{\max}(\rho\to\phi) \le \sum_{i=1}^r p_i f_\textbf{y}(\mathbf{x}_i).
	\]
	
	In summary, by combining the derivations of the upper and lower bounds, the maximum distillation probability of the mixed state is exactly equal to the weighted sum of the success probabilities of the individual branches, i.e., \(P_{\max}(\rho \to \phi) = \sum_{i=1}^r p_i f_\mathbf{y}(\mathbf{x}_i)\).
	
\end{proof}
Theorem 4 is based on a strict orthogonal decomposition assumption: namely, there exists a set of mutually disjoint block diagonal projection operators \(\{P_i\}\) (satisfying \(P_i P_j = 0\)), which can perfectly decompose the mixed state \(\rho\) into mutually orthogonal pure state components, that is, \(P_i \rho P_i = p_i |\psi_i\rangle\langle\psi_i|\). The core utility of this assumption lies in ensuring that each pure state branch in the mixed state is physically "completely distinguishable". Therefore, we can separate them without interference through projection measurement, and then perform the optimal pure state transformation operation on each independent pure state branch separately. Finally, the success probabilities of each are directly summed linearly. Under this condition, the total maximum distillation probability of the mixed state is strictly equal to the weighted sum (i.e., the equation holds). However, for any given mixed state \(\rho\), its pure state ensemble decomposition usually does not satisfy this orthogonal condition. When the pure state components are mutually non-orthogonal, due to the indistinguishably of quantum mechanics, the measurement or operation process will inevitably introduce coherent term interference, making it impossible to perfectly separate them, and the original equation relationship is subsequently broken. To describe this general situation, corollary 2 abandons the orthogonality assumption and gives the universal upper bound inequality that the maximum success probability must obey for any finite pure state decomposition.

 \begin{corollary} For any finite pure-state decomposition of a mixed state \(\rho = \sum_i p_i |\psi_i\rangle\langle\psi_i|\), there exists the following universal upper bound:
\[
P_{\max}(\rho \to \phi) \le \sum_i p_i f_\mathbf{y}(\mathbf{x}_i)
\]
where \[f_\mathbf{y}(\mathbf{x}) = \min_{k: C_k(\mathbf{y})>0} \frac{C_k(\mathbf{x})}{C_k(\mathbf{y})}.\]
\end{corollary}

Since Theorem 4 does not utilize the orthogonality of $P_i$ when proving the upper bound, the proof of corollary 2 is straightforward.

corollary 2 provides a general theoretical bound for mixed-state distillation under arbitrary pure-state decomposition, namely \[
P_{\max}(\rho \to \phi) \le \inf_{\rho = \sum_i p_i |\psi_i\rangle\langle\psi_i|} \sum_i p_i f_\mathbf{y}(\mathbf{x}_i).
\] However, for general non-orthogonal decompositions, due to the existence of quantum coherence, this upper bound is usually a strict inequality and cannot be achieved. When the decomposition of the mixed state satisfies the orthogonal condition, this upper bound becomes "tight", that is, orthogonal decomposition ensures that this upper bound is achievable. To intuitively demonstrate the specific calculation process of the maximum distillation probability, we consider a specific example in a eight-dimensional Hilbert space. In this example, the mixed state can be perfectly decomposed into two mutually orthogonal pure-state components \(|\psi_1\rangle\) and \(|\psi_2\rangle\), thus satisfying the orthogonal condition in Theorem 4. The specific settings are as follows:

\textbf{Example 2}: Consider an \(8\)-dimensional Hilbert space partitioned into four basic blocks (each of dimension \(2\)):
\begin{align*}
	\Pi_1 = |1\rangle\langle1| + |2\rangle\langle2|, \quad \Pi_2 = |3\rangle\langle3| + |4\rangle\langle4|, \\
	\Pi_3 = |5\rangle\langle5| + |6\rangle\langle6|, \quad \Pi_4 = |7\rangle\langle7| + |8\rangle\langle8|.
\end{align*}
To ensure complete orthogonal isolation (\(P_1 P_2 = 0\)) as required by Theorem 4, we define the projectors:
\begin{equation*}
	P_1 = \Pi_1 + \Pi_2, \quad P_2 = \Pi_3 + \Pi_4.
\end{equation*}
We construct two pure state components that possess intra-block coherence within their respective domains:
\begin{align*}
	|\psi_1\rangle &= \sqrt{0.4}|1\rangle + \sqrt{0.2}|2\rangle + \sqrt{0.1}|3\rangle + \sqrt{0.3}|4\rangle, \\
	|\psi_2\rangle &= \sqrt{0.2}|5\rangle + \sqrt{0.1}|6\rangle + \sqrt{0.3}|7\rangle + \sqrt{0.4}|8\rangle.
\end{align*}
The mixed state is given by \(\rho = \frac{1}{2}|\psi_1\rangle\langle\psi_1| + \frac{1}{2}|\psi_2\rangle\langle\psi_2|\).
Consider a target state with the block probability vector \(\mathbf{y} = (0.5, 0.5, 0, 0)\). The corresponding block probability vectors for \(|\psi_1\rangle\) and \(|\psi_2\rangle\) are
\begin{equation*}
	\mathbf{x}_1 = (0.6, 0.4, 0, 0), \qquad \mathbf{x}_2 = (0, 0, 0.3, 0.7).
\end{equation*}
Calculating the tail monotones yields:
\begin{align*}
	C_1(\mathbf{y})=1, \quad & C_2(\mathbf{y})=0.5, \quad C_3(\mathbf{y})=0, \quad C_4(\mathbf{y})=0; \\
	C_1(\mathbf{x}_1)=1, \quad & C_2(\mathbf{x}_1)=0.4, \quad C_3(\mathbf{x}_1)=0, \quad C_4(\mathbf{x}_1)=0; \\
	C_1(\mathbf{x}_2)=1, \quad & C_2(\mathbf{x}_2)=0.3, \quad C_3(\mathbf{x}_2)=0, \quad C_4(\mathbf{x}_2)=0.
\end{align*}
Therefore,

\begin{align*}
	f_\mathbf{y}(\mathbf{x}_1) = \min\left\{1, \frac{0.4}{0.5}\right\} = 0.8, \\
	f_\mathbf{y}(\mathbf{x}_2) = \min\left\{1, \frac{0.3}{0.5}\right\} = 0.6.
\end{align*}

Thus, the maximum distillation probability is
\begin{equation*}
	P_{\max}(\rho \to \phi) = \frac{1}{2}f_\mathbf{y}(\mathbf{x}_1) + \frac{1}{2}f_\mathbf{y}(\mathbf{x}_2) = 0.7.
\end{equation*}

As mentioned earlier, for a general non-orthogonal ensemble decomposition, due to the presence of quantum interference, the maximum distillation success probability of the mixed state is typically strictly less than the weighted sum of the success probabilities of the individual pure-state branches; that is, the theoretical upper bound is often unattainable. To demonstrate the ideal scenario where the upper bound can be exactly achieved (i.e., the inequality reduces to an equality), we need to impose an orthogonality condition on the decomposition of the mixed state. Therefore, the subsequent Figures 2, and 3, along with the related numerical and geometric examples in this section, are all discussed under the premise that the two pure-state components \(|\psi_1\rangle\) and \(|\psi_2\rangle\) decomposed from the mixed state are mutually orthogonal (i.e., satisfying the block-incoherent orthogonal projections \(P_1 P_2 = 0\)). To illustrate this distillation process more clearly, we refer to Fig. 2. 

\begin{figure*}[htbp]
	\centering
	\includegraphics[width=\textwidth]{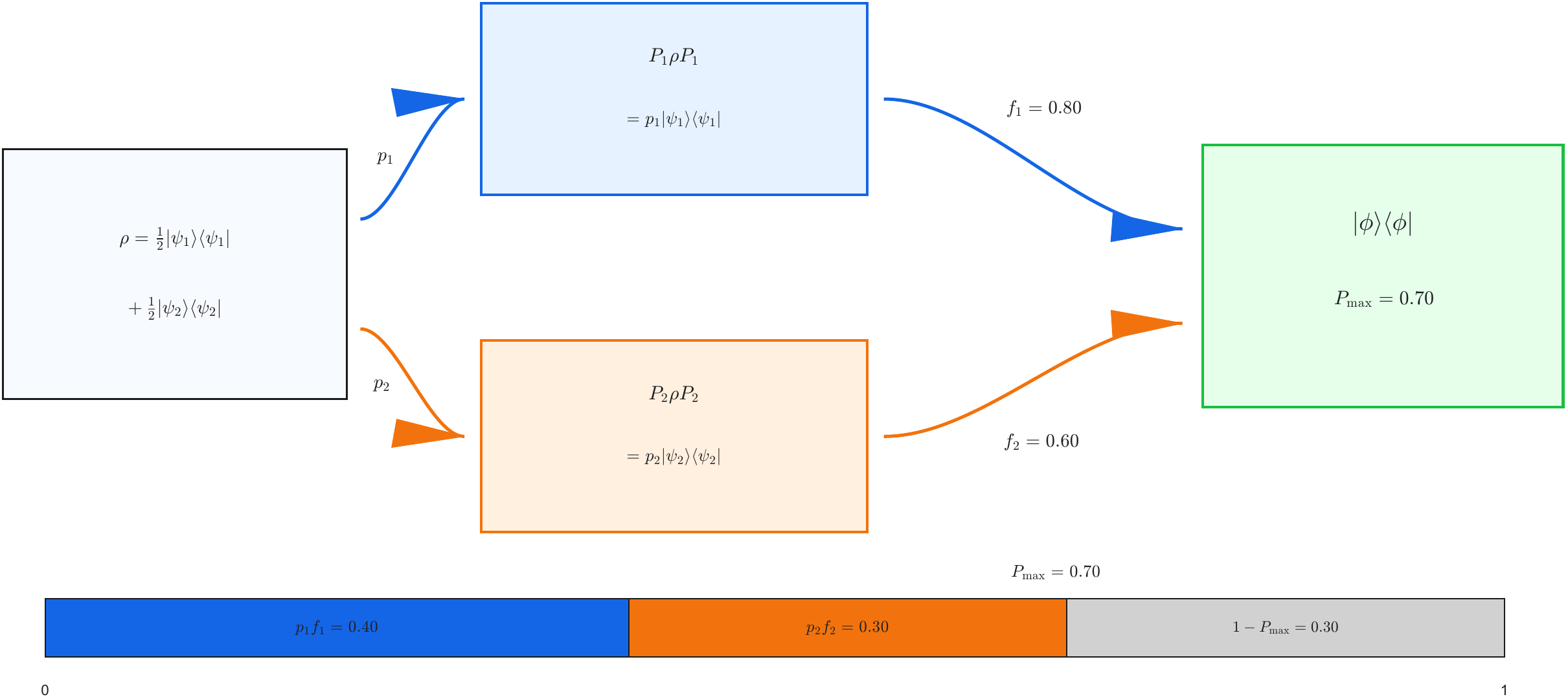}
	\caption{The flowchart of probabilistic distillation of the mixed state to a fixed pure target state under SBIO. The fixed mixed state consists of two mutually orthogonal weighted pure state components; after projection, the unnormalized pure state components are obtained respectively, and their conditional maximum success rates are 0.80 and 0.60. The two successful branches ultimately output the same target pure state, with a total maximum success rate of 0.70, and the remaining 0.30 is the failure probability.}
	\label{Fig.2}
\end{figure*}

In Fig. 2, we fix the mixed state from Example 2. The two middle boxes represent the unnormalized components obtained after the block incoherent projections, namely \(P_1\rho P_1 = p_1|\psi_1\rangle\langle\psi_1|\) and \(P_2\rho P_2 = p_2|\psi_2\rangle\langle\psi_2|\), where \(p_1 = p_2 = \frac{1}{2}\). As known from Example 2, the maximum success probabilities of converting these two components into the target pure state \(|\phi\rangle\langle\phi|\) are \(f_1 = 0.80\) and \(f_2 = 0.60\), respectively. Both successful branches ultimately output the same target pure state \(|\phi\rangle\langle\phi|\). Therefore, the total maximum distillation probability is:
\[
P_{\max} = p_1f_1 + p_2f_2 = 0.50 \times 0.80 + 0.50 \times 0.60 = 0.70.
\]
The bottom color bar is divided into three parts, where the first two parts (blue and orange) represent the contributions from the successful branches to the pure state, and the gray part represents the failure probability.

Having understood the probabilistic decomposition of the distillation process, we now fix the initial mixed state and study which target pure states can be reached and with what maximum probability. Unlike a pure state, a mixed state cannot be represented by a single point in the probability simplex. Instead, under the orthogonal block-coherent decomposition considered in Theorem 4, we describe the mixed state through its weighted pure components and treat each component as an individual pure-state source. For a target pure state with block probability vector \(\mathbf{y}\), the maximum distillation probability is
\begin{equation}
	P_{\max}(\rho\to\phi)
	=
	\sum_i p_i f_{\mathbf{y}}(\mathbf{x}_i),
\end{equation}
where \(\mathbf{x}_i\) is the block probability vector of the \(i\)-th pure component and \(f_{\mathbf{y}}(\mathbf{x}_i)\) is its conditional maximum success probability. By assigning this quantity to every point of the target probability simplex, we obtain a geometric representation of the target pure-state conversion region shown in Fig.~3. The resulting distribution reveals not only quantitatively how the success probability changes with the target block probabilities, but also qualitatively which target states are inaccessible because of the block-coherence rank constraint. In particular, targets whose block-coherence rank exceeds that of every available source component satisfy \(P_{\max}=0\), whereas the remaining targets form the feasible region and are represented by the colored portion of the simplex. This geometric picture therefore connects the component-wise distillation probabilities with the overall distillation capability of the mixed state.

\begin{figure*}[htbp]
	\centering
	\includegraphics[width=\textwidth]{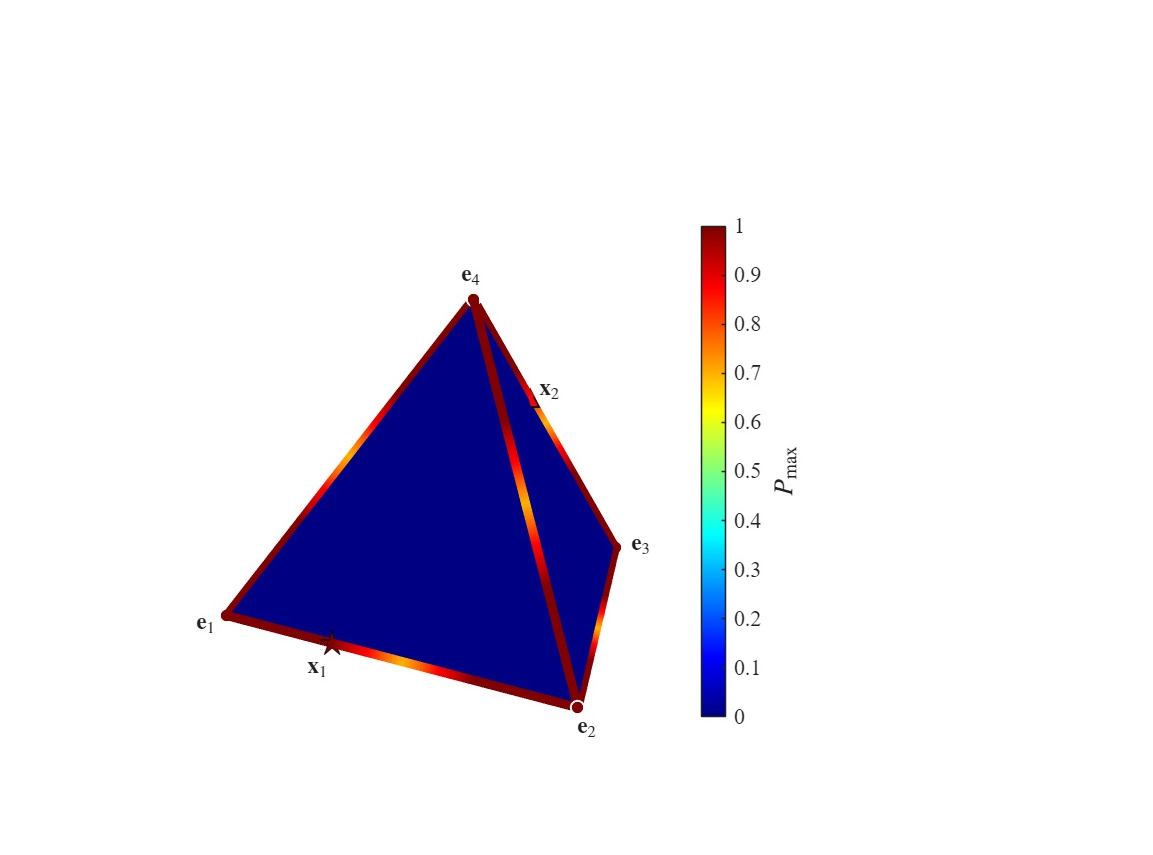}
	\caption{Geometric topography of mixed-state distillation probability. The regular tetrahedron represents the 3-dimensional probability simplex spanned by four-dimensional block probability vectors \(\mathbf{y} = (y_1, y_2, y_3, y_4)\). The four vertices \(e_1, e_2, e_3, e_4\) correspond to pure states with all probability concentrated in a single block. The color mapping represents the maximum distillation success probability \(P_{\max}\), ranging from \(0\) (dark blue) to \(1\) (dark red). The initial mixed state is fixed by two orthogonal components with block coherence rank \(r_b=2\), whose probability vectors are marked by an asterisk and a triangle, respectively. The deep blue interior region indicates the infeasible region (\(P_{\max}=0\)) for target states with \(r_b \ge 3\)}
	\label{Fig.3}
\end{figure*}

To intuitively visualize the strict physical constraints imposed by the block coherence rank, we map the four-dimensional block probability vectors onto a three-dimensional probability simplex (a regular tetrahedron), as shown in FIG. 3. We consider an 8-dimensional Hilbert space partitioned into four 2-dimensional blocks, with the corresponding fundamental block projectors defined as
\begin{align*}
	\Pi_1 = |1\rangle\langle1| + |2\rangle\langle2|, \quad \Pi_2 = |3\rangle\langle3| + |4\rangle\langle4|, \\
	\Pi_3 = |5\rangle\langle5| + |6\rangle\langle6|, \quad \Pi_4 = |7\rangle\langle7| + |8\rangle\langle8|.
\end{align*}

We fix an initial mixed state \(\rho = \frac{1}{2}|\psi_1\rangle\langle\psi_1| + \frac{1}{2}|\psi_2\rangle\langle\psi_2|\), which is composed of two mutually orthogonal pure-state components:
\[
|\psi_1\rangle = \sqrt{0.4}|1\rangle + \sqrt{0.3}|2\rangle + \sqrt{0.2}|3\rangle + \sqrt{0.1}|4\rangle,
\]
\[
|\psi_2\rangle = \sqrt{0.2}|5\rangle + \sqrt{0.2}|6\rangle + \sqrt{0.3}|7\rangle + \sqrt{0.3}|8\rangle.
\]

To perfectly separate these components, we define the corresponding projection maps \(P_1 = \Pi_1 + \Pi_2\) and \(P_2 = \Pi_3 + \Pi_4\), which strictly satisfy the orthogonality condition \(P_1 P_2 = 0\). Due to the intra-block coherent superpositions within these pure states, we sum the probabilities of the basis vectors within each block to obtain their corresponding block probability vectors: \(\mathbf{x}_1 = (0.7, 0.3, 0, 0)\) and \(\mathbf{x}_2 = (0, 0, 0.4, 0.6)\), respectively. Let the target pure state be \(\phi\), and the corresponding block probability vector be \(\mathbf{y} = (y_1, y_2, y_3, y_4)\).

The deep blue interior region in the figure represents a completely infeasible dead zone, where the maximum distillation probability is strictly zero. This is because any target state represented by a point in the interior (or on the faces) of the tetrahedron contains three or four non-zero blocks (i.e., the block coherence rank \(r_b \ge 3\)). According to the rank condition in Theorem 3, since the initial source components have a block coherence rank of only \(r_b = 2\), it is physically impossible to distill a target state with \(r_b \ge 3\) from them. Therefore, the distillation probability in this region is \(P_{\max} = 0\). Successful probabilistic distillation only occurs along the six edges (where the target state has a coherence rank of \(r_b \le 2\)).

\section{Conclusion And discussion}

In this paper, under a fixed orthogonal block decomposition in a finite-dimensional Hilbert space, we systematically investigate the probabilistic manipulation of block coherence via SBIO, including single-shot probabilistic conversion between pure block coherent states and the single-shot distillation of a target pure state from mixed states. By introducing block probability vectors, block coherence rank, and tail monotones, we transform the problem of probabilistic block coherence conversion into a quantitative analysis of the block probability distributions and their tail structures.

For pure block coherent states, we first prove the necessary and sufficient condition for non-zero probability conversion: the block coherence rank of the source state is not less than that of the target state. This condition indicates that SBIO cannot increase the number of non-zero blocks. Furthermore, using the tail monotones
\(
C_k(\mathbf a)=\sum_{i=k}^{m}a_i^\downarrow,
\)
we obtain the exact expression for the maximum success probability:
\[
P_{\max}^{\mathrm{SBIO}}(\mathbf x\to\mathbf y)
=
\min_{k:C_k(\mathbf y)>0}
\frac{C_k(\mathbf x)}{C_k(\mathbf y)}.
\]
When the block probability vectors satisfy the deterministic conversion conditions, the above formula yields \(P_{\max}=1\). When only the block coherence rank condition is satisfied but the probability distributions do not meet the deterministic conversion conditions, the conversion can only succeed with a probability less than 1, making failure branches unavoidable.

For mixed states, we establish the necessary and sufficient condition for a target pure state to be distilled with a non-zero probability: there exists a block incoherent projection \(P\) such that
\[
\frac{P\rho P}{\operatorname{Tr}(P\rho P)}
\]
is a pure block coherent state, and its block coherence rank is not less than that of the target state. Furthermore, under the structural assumption that the mixed state has an orthogonal pure-state decomposition
\(
\rho=\sum_{i=1}^{r}p_i|\psi_i\rangle\langle\psi_i|\) and \(P_iP_j=\delta_{ij}P_i,
\)
we prove that the maximum distillation probability equals the weighted sum of the optimal conversion probabilities of the individual orthogonal components:
\[
P_{\max}(\rho\to\phi)
=
\sum_{i=1}^{r}p_i
\min_{k:C_k(\mathbf y)>0}
\frac{C_k(\mathbf x_i)}{C_k(\mathbf y)}.
\]
For general non-orthogonal pure-state decompositions, we further provide a universal upper bound on the success probability.

Compared to deterministic block coherence conversion, allowing failure branches significantly relaxes the conversion conditions. Deterministic conversion requires the block probability vectors of the source and target states to satisfy the majorization relation, whereas probabilistic conversion only needs the block coherence rank condition to guarantee positive-probability feasibility; when the majorization condition is not met, the target state can still be achieved by sacrificing the success probability. This perspective helps to analyze the optimal utilization of block coherence under finite success probability conditions.

The discussion in this paper is still limited to finite dimensions, ideal SBIO, and the single-copy post-selected framework, and assumes that the target is an exact pure block coherent state. In practical quantum information processing, noise, operational errors, and finite measurement precision are typically present; therefore, extending the current results to approximate conversion with error tolerance, smoothed success probabilities, and noisy block coherence operations is of great significance. Furthermore, we have fixed the block decomposition of the Hilbert space, whereas in some physical systems, the block structure itself may be adjustable. Future research could further investigate the impact of block decomposition optimization on conversion probability and distillation efficiency. Another natural direction for generalization is the multi-copy and asymptotic scenario. This paper provides the optimal success probability for a single-shot operation, whereas multi-copy block coherence distillation typically involves independent and identically distributed inputs, collective operations, and asymptotic resource rates. Generalizing the ideas of block coherence rank, tail monotones, and block probability vectors to the multi-copy case may yield new criteria and resource rate expressions for block coherence distillation. Meanwhile, combining the theoretical results of this paper with block incoherent operations in specific physical platforms is expected to provide operable protocol design guidelines for the practical application of block coherence in quantum information tasks.

\end {document}